\documentclass[twocolumn]{aastex63}

\newcommand{\jwst}{\textit{JWST}}
\newcommand{\hst}{\textit{HST}}
\newcommand{\rst}{\textit{Roman}}
\newcommand{\euclid}{\textit{Euclid}}

\newcommand{\ncand}{65}                  
\newcommand{\ncandDraco}{59}                  
\newcommand{\ncandAbell}{6}                             
               
\newcommand{\areatot}{0.90}

\newcommand{\muvrange}{{\ensuremath{-19.3} to \ensuremath{-22.7}}}

\newif\ifshowmuvz
\showmuvzfalse

\received{n/a}
\revised{n/a}
\accepted{n/a}

\submitjournal{\apjl}

\shorttitle{Luminous $z\sim8$--11 Galaxies with Roman}
\shortauthors{Kokorev et al.}

\usepackage{xcolor}
\usepackage{amsmath}
\usepackage[normalem]{ulem}
\usepackage[para]{threeparttable}
\usepackage{enumitem}

\makeatletter
\newenvironment{appendixfigure}
  {\par\medskip\noindent
   \begin{minipage}{\linewidth}
   \def\@captype{figure}\centering}
  {\end{minipage}\par\medskip}

\newenvironment{appendixtable}
  {\par\medskip\noindent
   \begin{minipage}{\linewidth}
   \def\@captype{table}\centering}
  {\end{minipage}\par\medskip}
\makeatother

\begin{document}

\title{A New Window on Cosmic Dawn: UV-Bright Galaxies in the First \textit{Roman} Observations}

\correspondingauthor{Vasily Kokorev}
\email{vkokorev@utexas.edu}

\author[0000-0002-5588-9156]{Vasily Kokorev}
\altaffiliation{NASA Hubble Fellow}
\affiliation{Department of Astronomy, The University of Texas at Austin, Austin, TX 78712, USA}
\affiliation{Cosmic Frontier Center, The University of Texas at Austin, Austin, TX 78712, USA}

\author[0000-0002-0302-2577]{John Chisholm}
\affiliation{Department of Astronomy, The University of Texas at Austin, Austin, TX 78712, USA}
\affiliation{Cosmic Frontier Center, The University of Texas at Austin, Austin, TX 78712, USA}

\author[0000-0001-8519-1130]{Steven L. Finkelstein}
\affiliation{Department of Astronomy, The University of Texas at Austin, Austin, TX 78712, USA}
\affiliation{Cosmic Frontier Center, The University of Texas at Austin, Austin, TX 78712, USA}

\author[0000-0002-5104-8245]{Pierluigi Rinaldi}
\affiliation{Department of Astronomy, The University of Texas at Austin, Austin, TX 78712, USA}
\affiliation{Cosmic Frontier Center, The University of Texas at Austin, Austin, TX 78712, USA}

\author[0000-0001-6278-032X]{Lukas J. Furtak}
\affiliation{Department of Astronomy, The University of Texas at Austin, Austin, TX 78712, USA}
\affiliation{Cosmic Frontier Center, The University of Texas at Austin, Austin, TX 78712, USA}

\author[0000-0002-7570-0824]{Hakim Atek}
\affiliation{Institut d'Astrophysique de Paris, CNRS, Sorbonne Universit\'e, 98bis Boulevard Arago, 75014, Paris, France}
\affiliation{Institute of Physics, Laboratory of Astrophysics, \'Ecole
Polytechnique F\'ed\'erale de Lausanne, Observatoire de Sauverny,
Chemin Pegasi 51, 1290 Versoix, Switzerland}

\author[0000-0002-4153-053X]{Danielle A. Berg}
\affiliation{Department of Astronomy, The University of Texas at Austin, Austin, TX 78712, USA}
\affiliation{Cosmic Frontier Center, The University of Texas at Austin, Austin, TX 78712, USA}

\author[0000-0002-9604-343X]{Michael Boylan-Kolchin}
\affiliation{Department of Astronomy, The University of Texas at Austin, Austin, TX 78712, USA}
\affiliation{Cosmic Frontier Center, The University of Texas at Austin, Austin, TX 78712, USA}
\affiliation{Weinberg Institute for Theoretical Physics, The University of Texas at Austin, Austin, TX 78712, USA}

\author[0000-0002-1998-5677]{Maya H. Debski}
\affiliation{Department of Astronomy, The University of Texas at Austin, Austin, TX 78712, USA}
\affiliation{Cosmic Frontier Center, The University of Texas at Austin, Austin, TX 78712, USA}

\author[0000-0001-7201-5066]{Seiji Fujimoto}
\affiliation{David A. Dunlap Department of Astronomy and Astrophysics, University of Toronto, Toronto, Canada}
\affiliation{Dunlap Institute for Astronomy and Astrophysics, 50 St. George Street, Toronto, Ontario, M5S 3H4, Canada}

\author[0009-0004-4725-8559]{Michelle Jecmen}
\affiliation{Department of Astronomy, The University of Texas at Austin, Austin, TX 78712, USA}
\affiliation{Cosmic Frontier Center, The University of Texas at Austin, Austin, TX 78712, USA}

\author[0000-0001-5538-2614]{Kristen B.~W. McQuinn}
\affiliation{Space Telescope Science Institute, 3700 San Martin Drive, Baltimore, MD 21218, USA}
\affiliation{Department of Physics and Astronomy, Rutgers, The State University of New Jersey, 136 Frelinghuysen Rd, Piscataway, NJ 08854, USA}
\affiliation{Department of Physics and Astronomy, The Johns Hopkins University, 3400 N. Charles Street, Baltimore, MD 21218, USA}
\email{}

\author[0000-0002-8984-0465]{Julian B. Mu\~noz}
\affiliation{Department of Astronomy, The University of Texas at Austin, Austin, TX 78712, USA}
\affiliation{Cosmic Frontier Center, The University of Texas at Austin, Austin, TX 78712, USA}
\affiliation{Weinberg Institute for Theoretical Physics, The University of Texas at Austin, Austin, TX 78712, USA}

\author[0000-0003-1282-7454]{Anthony J. Taylor}
\affiliation{Department of Astronomy, The University of Texas at Austin, Austin, TX 78712, USA}
\affiliation{Cosmic Frontier Center, The University of Texas at Austin, Austin, TX 78712, USA}

\author[0000-0001-6477-4011]{Francesco Valentino}
\affiliation{Cosmic Dawn Center (DAWN), Denmark}
\affiliation{DTU Space, Technical University of Denmark, Elektrovej 327, DK-2800 Kgs. Lyngby, Denmark}

\begin{abstract}
The rarest and most luminous galaxies at cosmic dawn offer a unique window into the physical processes governing the early assembly of galaxies and their supermassive black holes. The unexpected abundance of luminous galaxies revealed by \textit{JWST} has challenged our understanding of these processes, yet establishing the nature of this population requires cosmological volumes far exceeding those probed by existing surveys. Using just 37 hours of commissioning imaging with the Wide Field Instrument on the Nancy Grace Roman Space Telescope, we search for luminous galaxies at $z\sim8$--11 across $0.90$\,deg$^2$ in the Draco and Abell~3128 fields, covering nearly half the area surveyed by extragalactic \textit{JWST}/NIRCam imaging over its first four years of operations. Beyond its remarkable survey efficiency, the extended near-infrared wavelength coverage of \textit{Roman} compared to \textit{HST} provides crucial leverage in distinguishing $z\sim$ 8--10 galaxies from contaminants. We identify \ncand\ galaxy candidates spanning $M_{\rm UV}=-22.7$ to $-19.3$, rivaling the most luminous galaxies discovered by \textit{JWST} at comparable redshifts. Our measurements of the UV luminosity function agree remarkably well with those from \textit{JWST} and ground-based surveys, independently supporting the excess of UV-bright galaxies at $z\sim10$ relative to pre-\textit{JWST} theoretical expectations. We spatially resolve more than half of our candidates, with several of the brightest systems exhibiting irregular morphologies or close companions, making them compelling targets for spatially resolved spectroscopy with \textit{JWST}. While \textit{JWST} opened the frontier of galaxy formation, \textit{Roman} is poised to discover the rarest and most-luminous galaxies at cosmic dawn further advancing our theories of black hole and galaxy formation.
\end{abstract}


\section{Introduction}
\label{sec:intro}

\jwst\ has pushed the frontier of galaxy surveys to within a few hundred Myr of the Big Bang, with a growing sample of spectroscopically confirmed galaxies at $z>10$ \citep[e.g.,][]{curtislake23,robertson23,arrabal_haro23,harikane24,castellano24,carniani24,naidu26}. One of its most surprising results is the abundance of UV-bright galaxies at $z\gtrsim9$, which exceeds most pre-launch expectations \citep{finkelstein24,chemerynska24,harikane24,boylan-kolchin23,yung24,casey24}. This excess has been attributed to changes in the efficiency and mode of star formation in early galaxies. Higher gas and dark matter densities may drive more efficient star formation
\citep{dekel23, boylan-kolchin2025, somerville25}, while stochastic bursts of star formation \citep{mason23,shen23,sun_g23,kravtsov24,gelli24} and reduced dust attenuation, potentially driven by dusty outflows \citep{ferrara23}, may further enhance the observed UV luminosities. Additionally, the high abundance of accreting SMBHs \citep{harikane22,taylor25_bh} may contribute to the observed UV emission, particularly at the highest luminosities. The bright end of the UV luminosity function (UVLF) is particularly sensitive to these mechanisms.

\begin{figure*}
\centering
\includegraphics[width=\textwidth]{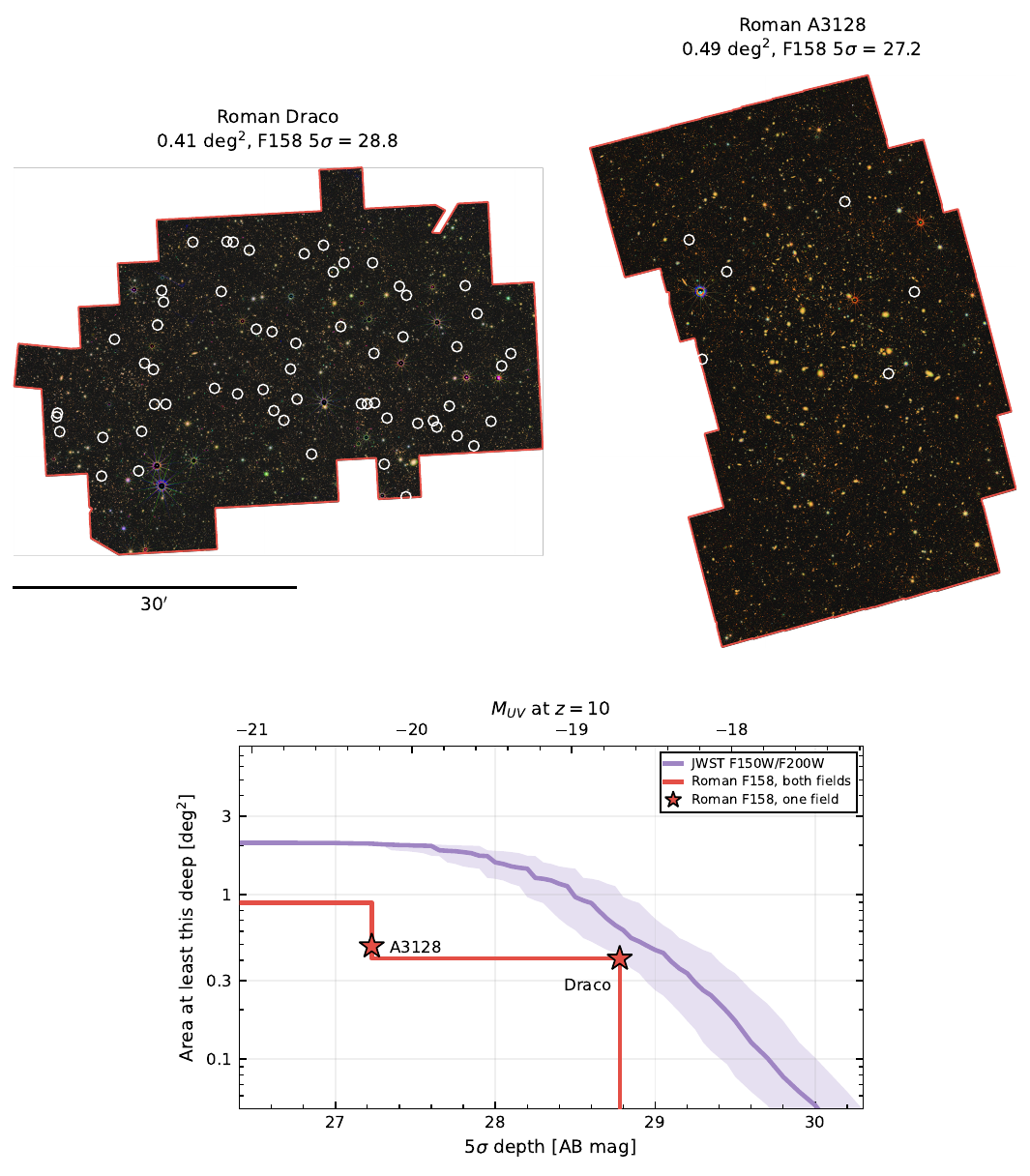}
\caption{\textbf{In less than two days of integration time, 
\rst\ has already covered nearly half the area surveyed by 
\jwst/NIRCam over four years.}
\textbf{Top:} RGB mosaics of the Draco and A3128 fields with the positions of our high-$z$ galaxy candidates marked by white circles. \textbf{Bottom:} Cumulative survey area as a function of $5\sigma$ total point-source depth for \rst/F158 (red) and 
\jwst/NIRCam F150W or F200W (purple). The red stars indicate 
the area and median depth of each individual \rst\ field. 
The \jwst\ coverage is derived from the DAWN JWST Archive 
\citep[DJA;][]{valentino23}, with exposure times converted 
to depths following \citet{mcleod26}.}
\label{fig:footprint}
\end{figure*}

The bright end is, however, where the relatively small field of view of \jwst\ becomes a limitation. Even the largest contiguous \jwst\ imaging survey, COSMOS-Web, covers only $0.54$\,deg$^2$ \citep{casey23_cosmosweb}, while recent searches combining multiple NIRCam fields cover $\gtrsim0.6$\,deg$^2$ \citep{mcleod26}, or $0.28$\,deg$^2$ across independent pure-parallel sightlines \citep{weibel26}. At $M_{\rm UV}\lesssim-21$ and $z\gtrsim9$, the small numbers of galaxies found in these surveys result in substantial uncertainties due to Poisson noise and cosmic variance \citep{franco25,weibel26}. Prior to \jwst, ground-based near-infrared surveys covering several square degrees found evidence for a double power law rather than a Schechter function at the bright end, and remarkably little evolution between $z\simeq8$ and $10$ \citep{bowler14,bowler15,oesch18,bowler20,stefanon19,kauffmann22,varadaraj23}. More recently, wide-area pure-parallel programs \citep{rojasruiz25} and \euclid\ \citep{mellier25,euclid_q1_highz} have extended searches for luminous galaxies, although their relatively shallow imaging limits them to the brightest sources.

The Nancy Grace \rst\ Space Telescope \citep{spergel15,akeson19} is particularly well suited to exploring this regime. Its Wide Field Instrument (WFI) covers $0.28$\,deg$^2$ in a single pointing, approximately 100 times the area of a NIRCam pointing, and was designed, in part, to uncover large samples of luminous galaxies in the epoch of reionization \citep{waters16,bagley26_roman}. While Roman does not sample wavelengths as red as \jwst\, and thus cannot push the redshift frontier further, Roman's sensitivity out to $\lambda_{\rm obs}\sim2$ $\mu$m does make it highly capable of discovering galaxies out to $z\sim12$. In this Letter, we show that it has already done so. In just under two days of integration time ($\sim37$\,hr) during commissioning, \textit{Roman} has obtained imaging sufficiently deep for searches for galaxies at $z\gtrsim8$ across \areatot\,deg$^2$ in two extragalactic fields, observed in five or more filters and reaching $5\sigma$ total depths of $27.2-28.8$,AB in F158. This amounts to nearly half the total area covered by extragalactic \jwst/NIRCam imaging over its first four years of operations. These observations already offer an opportunity to independently assess the abundance of luminous galaxies revealed by \jwst, and to establish how effectively \rst\ can identify and characterize this population ahead of its much larger planned extragalactic surveys.

Throughout this work, we assume the cosmological parameters of \citet{planck20} and use the AB magnitude system \citep{oke74}.

\section{Data}
\label{sec:data}

\subsection{Roman WFI Imaging}
\label{sec:roman}
We use \textit{Roman}/WFI commissioning observations of the deep core of the Draco field (RA, Dec $\simeq264.2^\circ,+73.2^\circ$) and Abell 3128 (hereafter A3128; RA, Dec. $\simeq52.7^\circ,-52.5^\circ$). Draco was observed in six filters (F087, F106, F129, F146, F158, and F184), primarily through program 1084, supplemented by programs 1088, 1028, and 1033. A3128 was observed in five filters (F062, F106,
F146, F158, and F213) through program 1061.

At $z=8-11$, the Ly$\alpha$ break shifts from 1.09 to 1.46\,\micron, with F062 and F087 lying entirely blueward of the break, and F106 and F129 probing its location. F158 samples the rest-frame UV continuum at $\sim1300$--1750\,\AA, with the break entering the filter at $z\gtrsim10.4$. Crucially, F184 in Draco and F213 in A3128 provide an additional continuum measurement redward of the break, while the wide F146 band straddles it throughout our redshift range. 

We exclude blurred alignment and defocused imaging and treat A3128, a nearby cluster at $z=0.06$, as a blank field, assuming negligible magnification outside its core (see L. ~Furtak et al. in prep.) The total integration times in Draco and A3128 are 31.2 and 5.9\,hr, respectively. The imaging depths, exposure times, and areas are given in Table~\ref{tab:data}.

Combined, these two fields cover an area of \areatot\,deg$^2$ in F158, with more limited coverage in some of the other filters. In \autoref{fig:footprint}, we show the footprints of the two fields and compare their area and depth with all publicly available \jwst/NIRCam F150W or F200W imaging. At its F158 depth of 28.8\,AB, the Draco field alone covers more than half the area accumulated by \jwst\ at comparable depths over its first four years of operations. The A3128 imaging is considerably shallower (27.2\,AB in F158), with F106 reaching only 0.2\,mag deeper than F158, limiting our ability to robustly identify Lyman-break galaxies near the detection limit. During commissioning, \textit{Roman} also imaged $1.3$\,deg$^2$ of the North Ecliptic Pole (NEP) in five filters (F087, F106, F129, F158, and F184). We do not include this field in our search owing to its shallow imaging (66\,s per filter, reaching $5\sigma$ depths of $\simeq25$\,AB), which limits both our sensitivity to high-$z$ galaxies and our ability to robustly distinguish them from contaminants.

\begin{figure*}[t]
\centering
\includegraphics[width=\textwidth]{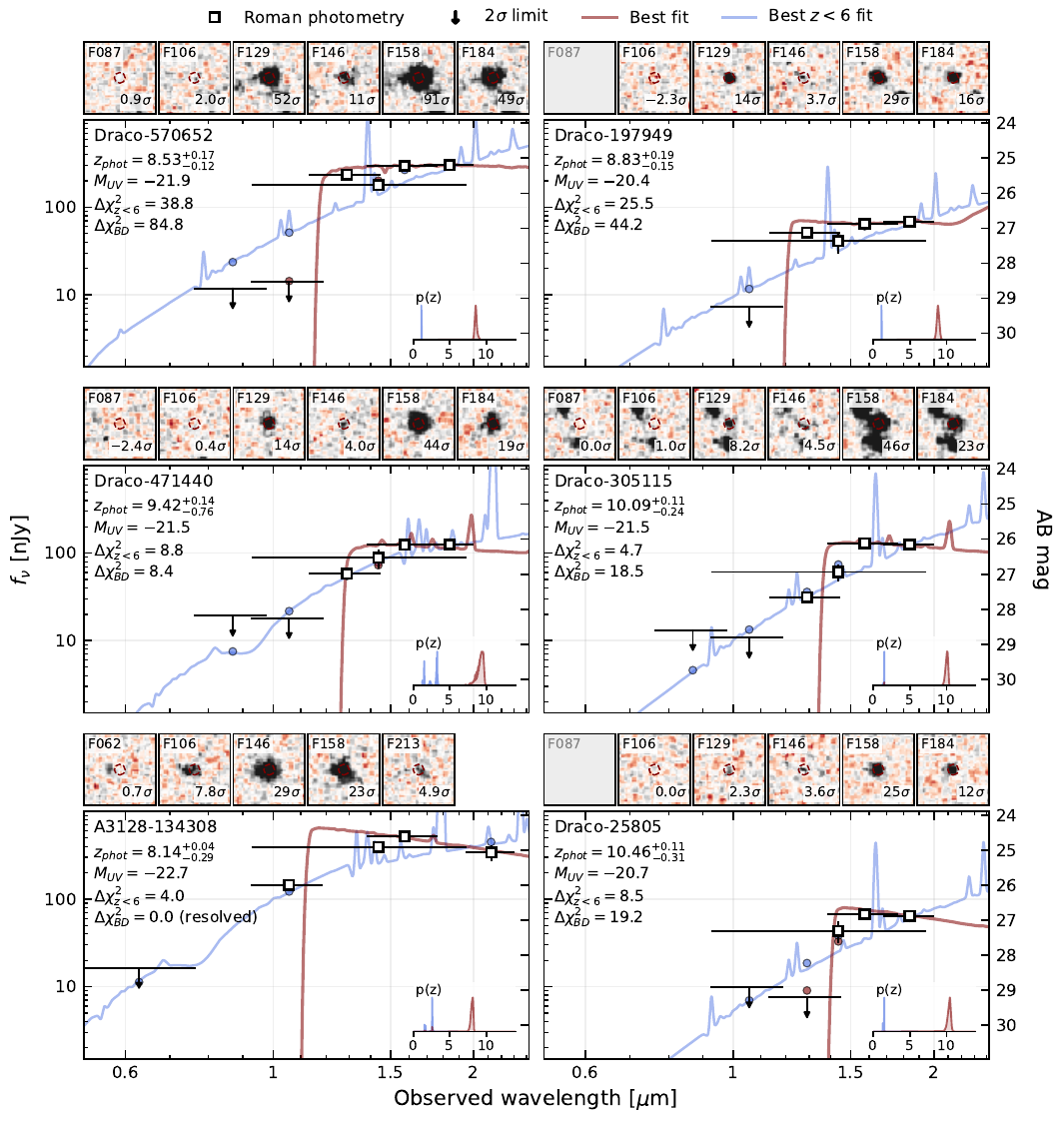}
\caption{\textbf{Examples of luminous galaxy candidates at
$z\sim8$--11 identified in the first \rst\ observations.}
For each source, we show the multi-band \rst\ cutouts with
S/N indicated. The best-fit free redshift and $z<6$ SEDs are shown in red and blue respectively. The observed total photometry and $2\sigma$ upper limits are shown as black symbols. Inset panels show the redshift probability distributions, $p(z)$.}
\label{fig:cands}
\end{figure*}

\subsection{Image Reduction}
\label{sec:reduction}
We start from the December 10th 2026 MAST level-2 calibrated exposures (\textsc{romancal} v1.2.0), by searching within and around the level-3 footprints instead of simply querying the official associations. Following procedures developed for \jwst\ imaging \citep[e.g.,][]{bagley23,rieke23,endsley24,kokorev25a}, we correct residual row and column 1/f noise, apply a custom sky flat in all filters, and mask unstable detector pixels in both fields.

We drizzle the exposures from each visit onto the standard STScI sky-cell grid with a pixel scale of $0\farcs{055}$ using \textsc{romancal}, and combine the visit mosaics with inverse-variance weights after subtracting their median backgrounds and masking corrupted pixels ($>20\sigma$ negative excursions or uncertainties
exceeding 20 times the local median, with masks dilated by 15 pixels). We subtract the background using the Moran's-$I$ method \citep{moran50,kokorev26_venus}. We do not apply any additional astrometric corrections, as the archival exposures are already registered to the \textit{Gaia} DR3 reference frame. Using $\sim1000$--1500 unsaturated \textit{Gaia} stars per filter and field, with positions propagated to the epoch of observation, we measure median astrometric offsets of $\lesssim2$\,mas in our final mosaics, with a star-to-star scatter of $\sim5$\,mas and a relative alignment between filters better than 1.5\,mas (see \autoref{fig:astrometry}). Our mosaics are 0.15--0.3\,mag deeper, based on the noise measured in randomly placed empty apertures, than the first-release MAST mosaics in test regions of both fields, owing to the updated calibration and 1/f noise reduction.

\subsection{Photometry and Photometric Redshifts}
\label{sec:phot}
Prior to measuring photometry, we PSF-match the mosaics in each field to the broadest PSF (F184 in Draco and F213 in A3128) using kernels generated with \texttt{pypher}
\citep{boucaud16}. We construct empirical PSFs in each filter by median-stacking isolated, unsaturated \textit{Gaia} DR3 stars ($18.5<G<21.5$; 900--1400 stars per filter in Draco and 840--900 in A3128). The resulting PSF FWHMs span $0\farcs16$--$0\farcs19$ in Draco and $0\farcs15$--$0\farcs21$ in A3128, within $\sim10\%$ of the in-flight PSF models after accounting for the drizzle kernel. We refer the reader to \citet{baker26_roman} for complementary tests of the PSF matching, astrometric alignment, and photometric calibration of the \rst\ commissioning imaging.

We detect sources in F158 with \textsc{sep} \citep{bertin96,sep}, the deepest band in Draco and a filter common to both fields that samples the rest-frame UV continuum over most of our redshift range. The detection parameters are presented in \autoref{tab:sep}. Photometry is measured in circular apertures on the PSF-matched images, with additional measurements in $D=0\farcs{3}$ apertures on the non-PSF matched mosaics for the dropout selection. We rescale the photometric uncertainties using 1,000 locally placed empty apertures \citep[see][]{endlsey24,kokorev25a} and derive total fluxes from the F158 Kron-to-aperture flux ratio, correcting for the flux outside the Kron aperture \citep[e.g.,][]{whitaker19,finkelstein24}. We independently assess the \rst\ photometric calibration against \textit{Euclid} DR1 imaging in A3128, finding median offsets of less than 0.01\,mag for both compact and resolved sources in F106 and F158 (\autoref{app:euclid}).

We estimate photometric redshifts using \textsc{Lazy.jl} \citep[v1.3.0;][]{akins24_lazy}, a computationally efficient Julia re-imagining of \textsc{eazy} \citep{brammer08}. Such computational efficiency is particularly valuable for \rst\ surveys, given that our photometric catalogs from the two commissioning fields alone already contain nearly one million sources. We adopt the standard \textsc{eazy} \textsc{sfhz} templates, supplemented with the templates of \citet{larson23_templates} and the dusty, emission-line-enhanced ``Schr\"odinger'' template \citep{naidu22_fix,arrabal_haro23}. We account for IGM absorption and the Ly$\alpha$ damping wing following \citet{inoue14,asada25}, adopt a template error function and a 5\% photometric error floor, and correct for Galactic extinction. We fit each source over $0<z<20$ and again at $z<6$, defining $\Delta\chi^2=\chi^2_{z<6}-\chi^2_{\rm free}$.

\begin{figure}[t]
\centering
\includegraphics[width=0.45\textwidth]{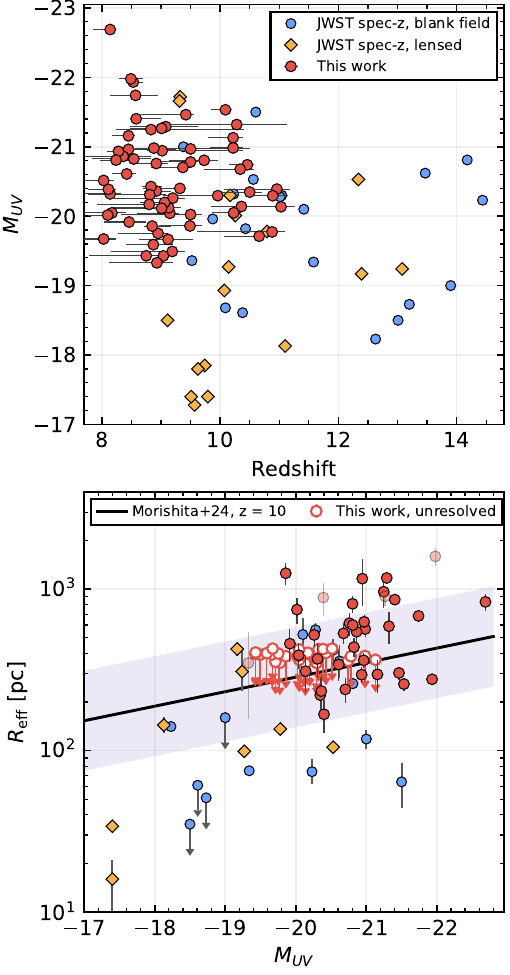}
\caption{\textbf{\rst\ recovers galaxies rivaling the most
luminous sources identified with \jwst\ at cosmic dawn.} \textbf{Top:} UV absolute magnitudes and redshifts of our candidates (red), compared with spectroscopically confirmed galaxies in blank and lensed fields.
\textbf{Bottom:} Effective radii as a function of UV luminosity, alongside the size--luminosity relation at $z=10$ from \citet{morishita24}. Open symbols indicate unresolved \rst\ sources. Literature measurements are drawn from the compilation of \citet{kokorev26_z15}, corrected for lensing
where applicable.}
\label{fig:muvz}
\end{figure}

\section{Selection}
\label{sec:selection}

\subsection{Selection Criteria}
Our selection follows recent \jwst\ searches \citep[e.g., but not limited to][]{bouwens23a,harikane23,finkelstein23_ceers1,donnan24,hainline24,casey24,franco24,willott24,whitler25,weibel26,atek26,kokorev25a,kokorev26_venus}, with additional checks specific to the first \rst\ observations.

We require that a source:
\begin{enumerate}[label=(\roman*),leftmargin=*,itemsep=0pt]
    \item has a best-fit $z_{\rm phot}>8$;
    \item has S/N\,$\geq3$ in at least two filters, with at least one at S/N\,$\geq5$;
    \item has S/N\,$<2$ in every \rst\ filter lying entirely blueward of Ly$\alpha$ at the lower 68\% redshift bound;
    \item has at least one such blueward filter with a $2\sigma$ limiting magnitude $\geq1$\,mag fainter than the first detected band redward of the break;
    \item has at least 50\% of its integrated $p(z)$ at $z>z_{\rm best}-2$ and at least 20\% within $z_{\rm best}\pm0.15(1+z_{\rm best})$;
    \item has $\Delta\chi^2>4$.
\end{enumerate}

These criteria are designed to minimize contamination from low-$z$ galaxies with strong Balmer breaks, dust attenuation, or extreme emission lines that can mimic the colors of high-$z$ galaxies \citep{arrabal_haro23,naidu22_fix,kokorev25a,kokorev26_venus}. The additional constraints on the continuum from F184 or F213 are particularly valuable in distinguishing these solutions. Our relatively inclusive $\Delta\chi^2$ threshold has been commonly adopted in recent \jwst\ studies \citep[e.g.,][]{donnan23,hainline24}. Further, we exclude sources within our stellar masks
(\autoref{app:data}), which is especially important since \rst\ diffraction spikes can be over-deblended into hundreds of spurious high-$z$ candidates. Of the 884,504 sources detected across the two fields, 110 satisfy our selection
criteria.

\begin{figure*}
\centering
\includegraphics[width=\textwidth]{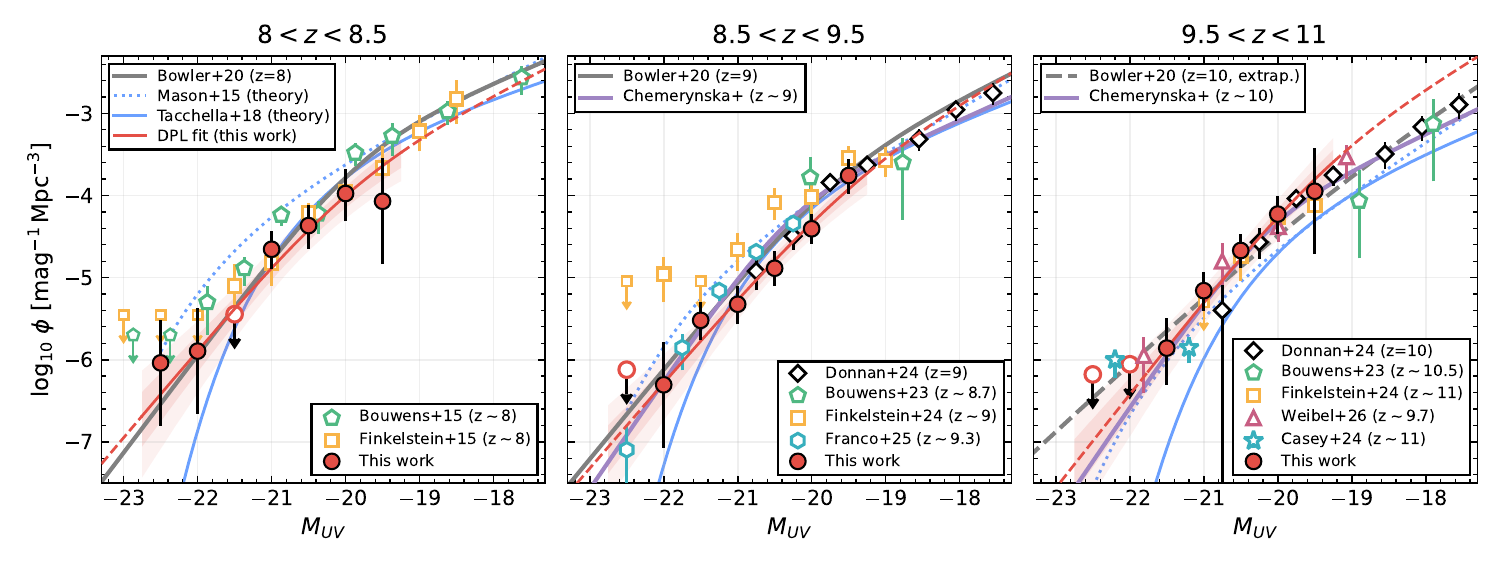}
\caption{\textbf{The first \rst\ measurements of the UV luminosity
function confirm the excess of UV-bright galaxies at cosmic dawn relative to pre-\jwst\ predictions.} Our measurements are shown as red circles, with open circles
and arrows indicating $1\sigma$ upper limits. The red curves and shaded regions show our DPL fits and their uncertainties, with dashed segments indicating extrapolations beyond the luminosity range probed by our data.
We compare with measurements from \citet{bouwens15,bouwens23a,finkelstein15,finkelstein24,donnan24,franco25,weibel26,casey24} and the DPL fits of \citet{bowler20,chemerynska24}. The dashed gray curve shows the extrapolation of the evolving DPL of \citet{bowler20} to $z=10$, while the blue curves show the pre-\jwst\ theoretical predictions of \citet{tacchella18,mason15}.}
\label{fig:uvlf}
\end{figure*}

\subsection{Sample Vetting}
\label{sec:sample}
We visually inspect the multi-band cutouts of all candidates for diffraction spikes not included in our star masks, sources close to bright low-$z$ galaxies and imaging artifacts. We also use individual visit mosaics to remove spurious sources. This leaves us with 68 candidates, 60 in Draco and 8 in A3128.

Finally, to assess contamination by cool Galactic stars \citep{hainline24_bd,bradac26,liu26_capotauro,gandolfi26}, we fit the candidate photometry with the LOWZ \citep{meisner21}, Sonora Elf Owl \citep{mukherjee24}, ATMO2020 \citep{phillips20}, and BT-Settl \citep{allard12} model grids, following
\citet{kokorev26_z15,hainline24_bd}. We reject 3 unresolved candidates better fit by an 800\,K dwarf templates, 1 in Draco and 2 in A3128. Of the remaining 65 candidates, 61 favor the galaxy solution with $\Delta\chi^2_{\rm BD}=\chi^2_{\rm BD}-\chi^2_{\rm gal}>4$. The other four objects are resolved (\autoref{sec:properties} and are therefore retained.

Our final sample comprises \ncand\ candidates (\ncandDraco\ in Draco and \ncandAbell\ in A3128). The disparity between the two fields primarily reflects the $\sim$1.6\,mag shallower F158 imaging in A3128, which limits our sensitivity to $M_{\rm UV}\lesssim-20.5$. We show the SEDs and cutouts of selected candidates in \autoref{fig:cands} and list the full sample in \autoref{tab:cands}.

\subsection{Lessons for High-$z$ Searches with \rst}
\label{sec:lessons}

Our search highlights several considerations for future \rst\ high-$z$ surveys. Deep imaging blueward of the Lyman break is essential, while F184 and F213 provide valuable constraints on the UV continuum beyond the wavelength coverage of \hst/WFC3. Although the wide F146 filter offers considerable sensitivity, its broad bandpass ($0.93$--$2.00\,\mu$m) straddles the Lyman break throughout our redshift range. Detections in F146 and F158 alone therefore provide limited leverage on the UV continuum shape and the rejection of contaminants.

Particular care must be taken with detector artifacts and diffraction spikes. Persistent hot pixels can mimic two-band dropouts when filters are observed at the same pointing ($z\simeq10$ for F146 and F158; see \autoref{fig:hotpix}), accounting for roughly a quarter of the two-band candidates in A3128 if left untreated. Masking unstable pixels before resampling and verifying detections across individual dithered exposures are therefore particularly important.

The superior NIR spatial resolution of \rst\ compared to \euclid/NISP provides additional leverage against stellar contamination, although intrinsically compact populations such as little red dots \citep{matthee23} require additional care. These considerations are especially relevant for the $\sim2400$\,deg$^2$ Medium Tier of the High Latitude Wide Area Survey, where the absence of filters redward of F158 makes deep ancillary imaging and morphological information particularly valuable.

\section{Results}
\label{sec:results}

\subsection{Properties of the Galaxy Candidates}
\label{sec:properties}

We derive $M_{\rm UV}$ from the best-fit templates at rest-frame 1500\,\AA. Our candidates span $z=8.03$--11.03 and $M_{\rm UV}=-22.7$ to $-19.3$, probing luminosities comparable to those of the $z\gtrsim10$ galaxies identified in COSMOS-Web \citep{casey24}, over three times the area of their initial search.
While individual measurements of the UV continuum slope are noisy owing to the limited filter coverage, we measure a median $\beta=-2.40\pm0.25$, consistent with young, relatively unobscured stellar populations and previous \jwst\ measurements at similar redshifts \citep{topping24,cullen24,jecmen26}.

We measure galaxy sizes in the native-resolution F158 images using \textsc{galfit} \citep{peng02,peng10}, fitting both a PSF-convolved S\'ersic profile ($n=1$) and a point source, with neighboring sources within $1\farcs0$ fit simultaneously. We resolve 38 of our \ncand\ candidates, with a median major-axis effective radius of $R_{\rm eff}=0.53$\,kpc ($0\farcs13$). For unresolved sources, where the S\'ersic and point-source profiles are indistinguishable, we adopt the PSF half width at half maximum ($0\farcs09$) as an upper limit, corresponding to $R_{\rm eff}\lesssim0.35$--0.43\,kpc.

In \autoref{fig:muvz}, we show the distribution of our candidates in the $M_{\rm UV}$--redshift and $M_{\rm UV}$--$R_{\rm eff}$ planes, alongside spectroscopically confirmed galaxies from the literature. Notably, all of our most luminous candidates ($M_{\rm UV}\lesssim-21.2$) are spatially resolved, with nearly half (5 of 11) exhibiting irregular morphologies or close companions, reminiscent of the high fraction of multi-component systems found among comparably luminous galaxies at $z\simeq7$ \citep[$>40\%$;][]{bowler17}. Our sample broadly follows the size--luminosity relation at $z=10$ from \citet{morishita24}, although some of our galaxies rival GN-z11 in UV luminosity while being considerably more extended. For instance, Draco-305115 ($z_{\rm phot}=10.1$, $M_{\rm UV}=-21.5$; \autoref{fig:cands}) has $R_{\rm eff}=258\pm24$\,pc, approximately four times the half-light radius of GN-z11 \citep{tacchella23}, despite their comparable UV luminosities. The structural diversity revealed by these early \rst\ observations makes our brightest galaxies particularly compelling targets for \jwst/NIRSpec IFU follow-up, enabling spatially resolved studies of their assembly and star formation.

\subsection{Building the UVLF}
\label{sec:uvlf_method}

We estimate our completeness through injection--recovery simulations \citep[e.g.,][]{atek18,chemerynska24,donnan24}. We generate mock galaxies uniformly over $7.5<z<11.5$ and $-23<M_{\rm UV}<-19$ in Draco ($-24.5<M_{\rm UV}<-20.5$ in A3128), with UV slopes drawn from a Gaussian distribution with $\beta=-2.0\pm0.25$ \citep[e.g.,][]{jecmen26} and the same IGM attenuation as in our photometric-redshift fits. We adopt exponential profiles with axis ratios drawn uniformly between 0.3 and 1 and sizes following the size--luminosity relation of \citet{shibuya15}, with 0.2\,dex scatter. We convolve the mocks with the empirical PSF in each band and inject them into the images before background subtraction. In total, we simulate $\sim70,000$ galaxies in Draco and $\sim60,000$ in A3128 and subject them to the same detection, photometry, selection, and automated vetting procedures as the real sources.

The detection completeness reaches $\sim95\%$ for bright sources, falling to 50\% at $m_{\rm F158}=27.8$ and 25.8 in Draco and A3128, respectively. The full selection completeness peaks at $\sim60\%$ and $\sim75\%$, dropping to 10\% at $M_{\rm UV}\simeq-20.1$ and $-21.4$, respectively. We restrict our UVLF measurements in A3128 to $M_{\rm UV}<-20.5$ and assume negligible incompleteness from visual vetting.

We compute the effective survey volumes by summing the comoving volumes represented by the recovered mocks in each redshift and magnitude bin, accounting for the spatially varying imaging depths and filter coverage. By binning the mocks on their recovered rather than input properties and weighting them by the evolving UVLF of \citet{bowler20} at their input redshifts and magnitudes, we account for photometric scatter and Eddington bias. This lowers our inferred number densities by 0.05-0.12\,dex. We derive the UVLF from the observed counts and effective volumes, accounting for Poisson uncertainties \citep{gehrels86}, cosmic variance \citep{trapp20}, and uncertainties in redshift and $M_{\rm UV}$ by resampling the redshift probability distributions. Empty magnitude bins are shown as $1\sigma$ upper limits \citep{gehrels86}.

\begin{deluxetable}{lccc}
\tabletypesize{\footnotesize}
\tablecaption{\rst\ UVLF and DPL fits\label{tab:uvlf}}
\tablehead{
\colhead{$M_{\rm UV}$} &
\colhead{$8<z<8.5$} &
\colhead{$8.5<z<9.5$} &
\colhead{$9.5<z<11$}}
\startdata
\multicolumn{4}{c}{$\log_{10}\phi$ (mag$^{-1}$ Mpc$^{-3}$)} \\
\hline
$-22.5$ & $-6.04^{+0.52}_{-0.76}$ & $<-6.12$ & $<-6.18$ \\
$-22.0$ & $-5.90^{+0.52}_{-0.78}$ & $-6.31^{+0.52}_{-0.79}$ & $<-6.06$ \\
$-21.5$ & $<-5.45$ & $-5.52^{+0.23}_{-0.24}$ & $-5.86^{+0.37}_{-0.45}$ \\
$-21.0$ & $-4.65^{+0.23}_{-0.25}$ & $-5.32^{+0.23}_{-0.24}$ & $-5.16^{+0.23}_{-0.25}$ \\
$-20.5$ & $-4.37^{+0.25}_{-0.28}$ & $-4.89^{+0.20}_{-0.22}$ & $-4.67^{+0.20}_{-0.22}$ \\
$-20.0$ & $-3.97^{+0.30}_{-0.34}$ & $-4.41^{+0.17}_{-0.18}$ & $-4.23^{+0.23}_{-0.24}$ \\
$-19.5$ & $-4.07^{+0.52}_{-0.77}$ & $-3.76^{+0.20}_{-0.22}$ & $-3.95^{+0.52}_{-0.75}$ \\
\hline
\multicolumn{4}{c}{Double power-law parameters} \\
\hline
$\log_{10}\phi^*$ & $-3.63^{+0.24}_{-0.30}$ & $-3.57^{+0.27}_{-0.31}$ & $-3.37^{+0.31}_{-0.34}$ \\
$M^*$ & $-19.90^{+0.34}_{-0.36}$ & $-19.44^{+0.33}_{-0.37}$ & $-19.34^{+0.37}_{-0.35}$ \\
$\alpha$ & $-2.13^{+0.31}_{-0.30}$ & $-2.28^{+0.32}_{-0.32}$ & $-2.32^{+0.34}_{-0.36}$ \\
$\beta$ & $-3.68^{+0.35}_{-0.44}$ & $-3.63^{+0.29}_{-0.33}$ & $-3.87^{+0.36}_{-0.37}$ \\
\enddata
\end{deluxetable}

\subsection{The Bright End of the UVLF}
\label{sec:uvlf}

In \autoref{fig:uvlf}, we present our first \rst\ constraints on the UVLF in three redshift bins, $8<z<8.5$, $8.5<z<9.5$, and $9.5<z<11$. Across all three redshift bins, we find remarkably good agreement with previous measurements from ground-based and \jwst\ surveys \citep{bowler20,bouwens23a,donnan24,chemerynska24,casey24,franco25,weibel26}. Our measurements at $z\sim8$--9 closely follow the double power-law (DPL) parametrization of \citet{bowler20}, while at $z\sim10$ they are consistent with both its extrapolation to higher redshifts and more recent \jwst\ measurements. We fit a DPL following the parametrization of \citet{bowler20}, with the resulting parameters presented in \autoref{tab:uvlf}. We find bright-end slopes of $\beta=-3.68^{+0.35}_{-0.44}$, $-3.63^{+0.29}_{-0.33}$, and $-3.87^{+0.36}_{-0.37}$ at $z\sim8$, 9, and 10, respectively, with no evidence for significant evolution. Our counts marginally favor the DPL of \citet{bowler20} over their Schechter function ($\Delta\chi^2\sim4.3$).

At the brightest luminosities, where the uncertainties in the UVLF are dominated by small-number statistics, the area probed by these first \textit{Roman} observations is already comparable to that of the largest existing \textit{JWST} searches. Combining these independent survey volumes could therefore reduce the statistical uncertainties on the bright-end UVLF by a factor of $\sim\sqrt{2}$ relative to \textit{JWST} alone, while also mitigating the effects of cosmic variance.

We also compare our measurements with the pre-\jwst\ model of \citet{tacchella18}, which assumes a redshift-independent star formation efficiency calibrated at $z=4$. While the model broadly reproduces the number densities at lower luminosities at $z\sim8$--9, it increasingly underpredicts the abundance of luminous galaxies. This is particularly apparent at $z\sim10$, where our inferred number densities at $M_{\rm UV}\sim-21$ exceed the model predictions by a factor of a few, recovering the same excess of UV-bright galaxies found with \jwst\ \citep{finkelstein24,donnan24,harikane24,weibel26}.

While several of the mechanisms discussed in \autoref{sec:intro} can reproduce the observed excess, they need not predict the same shape of the UVLF at
higher luminosities. With the much larger volumes probed by the upcoming \rst\ surveys, we will be able to establish whether the bright-end slope continues
to even higher luminosities ($M_{\rm UV}\lesssim-23$) or flattens as we begin to sample the faint end of the quasar luminosity function \citep{harikane22,leethochawalit23,finkelstein_bagley22}. This will be particularly valuable for constraining the contribution of accreting black holes to the UV-bright galaxy population at cosmic dawn.

Beyond the UVLF the large contiguous areas surveyed by \rst\ will enable measurements of galaxy clustering as a function of UV luminosity, which are
particularly challenging with the limited survey volumes of \jwst. By constraining the masses of the underlying dark matter halos, these measurements
will help distinguish between scenarios in which the excess is driven by enhanced star formation efficiencies or increased stochasticity in the UV luminosities of early galaxies \citep{sun_g23,munoz26}.

\section{Summary}
\label{sec:summary}

Using the first \rst\ commissioning observations, we search for luminous galaxies
at $z\sim8$--11 across \areatot\,deg$^2$ of imaging in the Draco and A3128 fields. We identify \ncand\ galaxy candidates with $M_{\rm UV}=$\,\muvrange. Their number densities agree with \jwst\ measurements at the same redshifts and, at $z\sim10$, exceed the pre-\jwst\ models \citep{mason15,tacchella18} by a factor of a few, independently confirming the abundance of bright galaxies at cosmic dawn. That \rst\ already recovers this population from commissioning data alone is a striking demonstration of its survey power. The High Latitude Wide Area Survey will extend this search over thousands of square degrees, enabling us to establish the shape of the UVLF at luminosities that remain largely inaccessible to \textit{JWST} surveys ($M_{\rm UV}\lesssim-23$), where the contribution from accreting SMBHs may become increasingly important. Furthermore, measurements of luminosity-dependent galaxy clustering will provide independent constraints on the physical origin of the excess of UV-bright galaxies, distinguishing between enhanced star formation efficiencies and increased stochasticity in the UV luminosities of early galaxies. That these populations can already be probed with commissioning data alone highlights the discovery potential of \textit{Roman} for studies of cosmic dawn.

\section*{Acknowledgments}
We would like to warmly thank the teams at NASA, the Space Telescope Science Institute (STScI), and IPAC, and everyone who worked on the Nancy Grace \textit{Roman} Space telescope, for opening yet another window onto our Universe. This work is based on observations made with the NASA Nancy Grace Roman Space Telescope. Roman is supported by NASA's Science Mission Directorate. The data were obtained from the Mikulski Archive for Space Telescopes at the Space Telescope Science Institute, which is operated by the Association of Universities for Research in Astronomy, Inc., under NASA contract NAS5-26555 for Roman.  These observations are associated with the  PIDs \# 1028, 1033, 1061, 1084, and 1088. V.~K., J.~C., P.~R., L.~F. and S.~F. acknowledge the UT Austin Cosmic Frontier Center. Support for this work was provided by NASA through the NASA Hubble Fellowship grant HST-HF2-51607.001-A awarded by STScI, which is operated by the Association of Universities for Research in Astronomy, Incorporated, under NASA contract NAS5-26555. MBK acknowledges support from NSF grant AST-2408247; HST-GO-16686, HST-AR-17028, JWST-GO-03788, and JWST-AR-06278 from STScI and from the Samuel T. and Fern Yanagisawa Regents Professorship in Astronomy at UT Austin. This research used the Canadian Advanced Network For Astronomy Research (CANFAR) operated in partnership by the Canadian Astronomy Data Centre and The Digital Research Alliance of Canada with support from the National Research Council of Canada, the Canadian Space Agency, CANARIE and the Canadian Foundation for Innovation.

\section*{Use of AI}
We used an AI coding agent (Claude Opus~5.5 and Fable~5.2) to adapt, combine, and execute existing data reduction and analysis codes on the \rst\ commissioning data. The methodology follows that developed for the \textit{JWST}/VENUS survey, with all scientific decisions, selection criteria, and validation performed by the authors. All galaxy candidates were visually inspected by V.K. Final \rst\ mosaics and flux densities were independently
validated against the MAST products. The authors take full responsibility for the content of this work.

\facilities{\rst, \euclid}
\software{Astropy \citep{astropy22}, grizli \citep{grizli}, sep \citep{sep}, pypher \citep{boucaud16}, EAZY \citep{brammer08}, romancal \citep{romancal}, Lazy.jl \citep{akins24_lazy}}

\clearpage
\appendix
\enlargethispage{36pt}
\raggedbottom

\noindent
\begin{minipage}[t]{0.48\textwidth}
\vspace{0pt}

\section{Imaging and Source Detection}
\label{app:data}

In \autoref{tab:data}, we summarize the median exposure
times, depths, and areas covered by each \rst\ filter in
Draco and A3128, prior to stellar masking. We exclude
regions within $0\farcs3$ of any \textit{Gaia} DR3 source
and within $3\arcsec+2\arcsec\times(19.5-G)$ of stars
with $G<19.5$. These masks, together with the spatially
varying depths and filter coverage, are accounted for
when computing the effective survey volumes
(\autoref{sec:uvlf_method}).

\begin{appendixtable}
\caption{Summary of the \rst\ imaging.}
\label{tab:data}
\footnotesize
\setlength{\tabcolsep}{3pt}
\renewcommand{\arraystretch}{1.12}
\begin{tabular}{llccc}
\hline\hline
Field & Filter & $t_{\rm exp}$ & $m_{5\sigma}$ & Area \\
      &        & (ks) & (AB) & (arcmin$^2$) \\
\hline
Draco & F087 & 1.76 & 27.80 & 1033 \\
      & F106 & 4.49 & 28.01 & 1477 \\
      & F129 & 6.76 & 28.27 & 1476 \\
      & F146 & 0.21 & 27.01 & 1159 \\
      & F158 & 29.9 & 28.78 & 1481 \\
      & F184 & 13.2 & 27.99 & 1480 \\
\hline
A3128 & F062 & 4.49 & 28.36 & 1753 \\
      & F106 & 1.93 & 27.43 & 1753 \\
      & F146 & 1.52 & 27.79 & 1753 \\
      & F158 & 1.93 & 27.23 & 1753 \\
      & F213 & 1.93 & 26.04 & 1753 \\
\hline
\end{tabular}

\smallskip
\raggedright
\textit{Note.} $5\sigma$ point-source depths are measured
in $D=0\farcs3$ apertures and corrected to total.
\end{appendixtable}

The \textsc{sep} source detection parameters are given
in \autoref{tab:sep}.

\begin{appendixtable}
\caption{\textsc{sep} detection parameters.}
\label{tab:sep}
\footnotesize
\setlength{\tabcolsep}{4pt}
\renewcommand{\arraystretch}{1.12}
\begin{tabular}{ll}
\hline\hline
Parameter & Value \\
\hline
Detection image       & F158 \\
Detection threshold   & $2.5\sigma$ \\
Minimum area          & 5 pixels \\
Filter kernel         & Gaussian ($7\times7$ pixels) \\
Filter FWHM           & 2.7 pixels \\
Deblending thresholds & 32 \\
Deblending contrast   & $10^{-4}$ \\
Cleaning              & No \\
Background mesh       & $32\times32$ pixels \\
Background filter     & $3\times3$ meshes \\
\hline
\end{tabular}
\end{appendixtable}

\end{minipage}%
\hfill%
\begin{minipage}[t]{0.48\textwidth}
\vspace{0pt}

\section{Photometric Calibration}
\label{app:euclid}

We verify the \rst\ flux calibration against \euclid\ DR1
imaging in A3128 \citep{Aussel2026,Kummel2026}, comparing
F106 with $Y_{\rm E}$ and F158 with $H_{\rm E}$ for
340 isolated galaxies and 100 \textit{Gaia} DR3 stars
\citep{GaiaDR3} ($18<m<21.5$) across ten sky cells.
We measure fluxes in identical $D=2\arcsec$ apertures
on the native pixels with local sky subtraction, correcting
for bandpass differences using BT-Settl models
\citep{Allard2012} for stars and power-law interpolation
between \euclid\ bands for galaxies.

In \autoref{fig:euclid}, galaxies show median offsets of
$+0.006$ and $+0.001$\,mag in F106 and F158, respectively,
with $\sim0.02$\,mag scatter. Stars are fainter in \rst\ by
0.03 and 0.05\,mag, respectively. We apply no additional
zero-point corrections given the agreement for galaxies.

\begin{appendixfigure}
\includegraphics[width=0.90\linewidth]{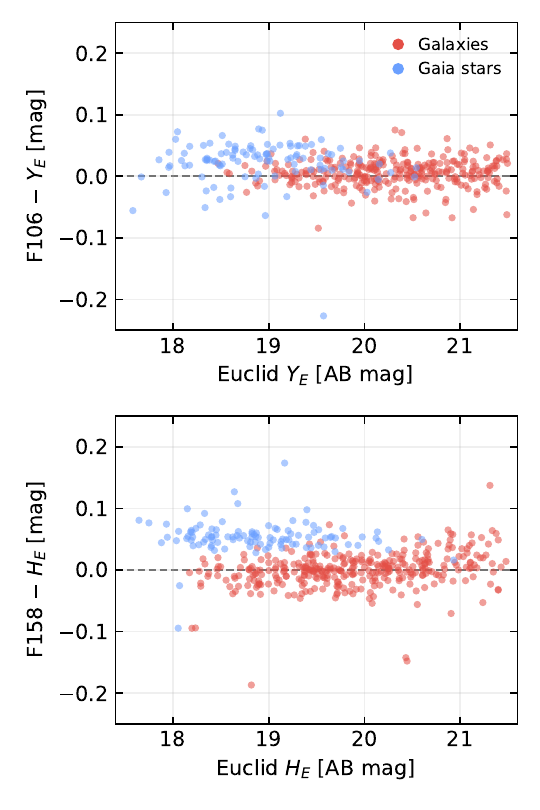}
\caption{\textbf{The median \rst--\euclid\ photometric
agreement for galaxies is better than 0.01\,mag.}
Bandpass-corrected magnitude differences for F106 (top)
and F158 (bottom) for galaxies (red) and \textit{Gaia}
stars (blue), measured in $D=2\arcsec$ apertures.}
\label{fig:euclid}
\end{appendixfigure}

\end{minipage}

\par\newpage

\section{Astrometric Calibration}
\label{app:astrometry}

In \autoref{fig:astrometry}, we show the astrometric
residuals of unsaturated \textit{Gaia} DR3 stars in
the F158 mosaics of both fields, after propagating
their positions to the epoch of the \rst\ observations.
The median offsets are below 2\,mas in both fields,
with a star-to-star scatter of 5--6\,mas.
The median positions measured in the other filters
agree with those in F158 to within 1.4\,mas in Draco
and 0.6\,mas in A3128.

\begin{appendixfigure}
\includegraphics[width=0.8\linewidth]{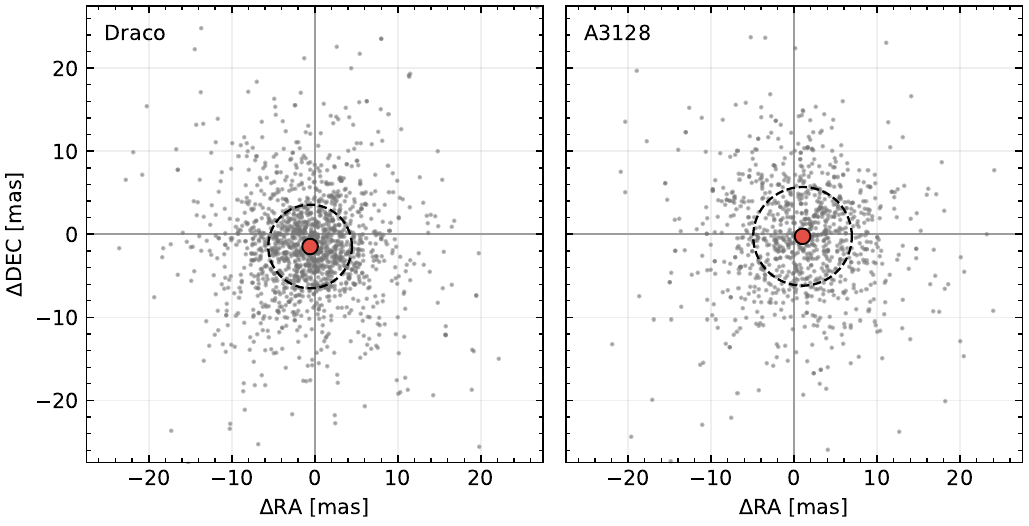}
\caption{\textbf{The absolute astrometry of the \rst\
mosaics agrees with \textit{Gaia} DR3 to within 2\,mas.}
Astrometric residuals in F158 for 1539 and 1022
\textit{Gaia} stars in Draco (left) and A3128 (right),
respectively. Individual stars are shown in gray,
with the median offsets indicated by red circles.
The dashed ellipses illustrate the scatter in the
astrometric residuals.}
\label{fig:astrometry}
\end{appendixfigure}

\section{Galaxy Candidates}
\label{app:candidates}

\subsection{Photometric Properties}

In \autoref{tab:cands}, we present the coordinates,
photometric properties, and sizes of our galaxy candidates.

\startlongtable
\begin{deluxetable}{lccccccccc}
\tabletypesize{\footnotesize}
\renewcommand{\arraystretch}{0.9}
\tablecaption{High-$z$ Galaxy Candidates\label{tab:cands}}
\tablehead{\colhead{ID} & \colhead{RA} & \colhead{DEC} & \colhead{$z_{\rm phot}$} & \colhead{$M_{\rm UV}$} & \colhead{$m_{\rm F158}$} & \colhead{$\beta$} & \colhead{$\Delta\chi^2_{\rm low\text{-}z}$} & \colhead{$\Delta\chi^2_{\rm BD}$} & \colhead{$R_{\rm eff}$} \\
\colhead{} & \colhead{(deg)} & \colhead{(deg)} & \colhead{} & \colhead{(mag)} & \colhead{(mag)} & \colhead{} & \colhead{} & \colhead{} & \colhead{(pc)}}
\startdata
Draco-114247 & 264.026407 & $+72.984524$ & $11.03^{+0.23}_{-0.60}$ & $-20.14$ & $27.75\pm0.08$ & $-3.14^{+1.22}_{-1.31}$ & 7.3 & 15.6 & $<347$ \\
Draco-219749 & 264.113757 & $+73.082138$ & $10.96^{+0.23}_{-0.90}$ & $-20.39$ & $27.45\pm0.10$ & $-3.17^{+1.34}_{-1.44}$ & 4.3 & 9.4 & $888\pm201$ \\
Draco-572298 & 263.948474 & $+73.355026$ & $10.89^{+0.25}_{-0.39}$ & $-20.30$ & $27.48\pm0.08$ & $-3.48^{+1.19}_{-1.30}$ & 9.9 & 17.3 & $<350$ \\
Draco-458542 & 264.970410 & $+73.212244$ & $10.66^{+0.24}_{-0.60}$ & $-19.71$ & $27.92\pm0.09$ & $-4.12^{+1.39}_{-1.59}$ & 6.2 & 10.4 & $<355$ \\
Draco-25805 & 263.586770 & $+72.965801$ & $10.46^{+0.11}_{-0.31}$ & $-20.74$ & $26.85\pm0.04$ & $-3.11^{+0.63}_{-0.67}$ & 8.5 & 19.2 & $<360$ \\
Draco-261949 & 264.982553 & $+73.071710$ & $10.36^{+0.17}_{-0.52}$ & $-20.14$ & $27.39\pm0.07$ & $-3.10^{+0.98}_{-1.07}$ & 4.6 & 9.5 & $311\pm81$ \\
Draco-530768 & 264.947318 & $+73.273670$ & $10.34^{+0.23}_{-0.61}$ & $-20.68$ & $26.81\pm0.05$ & $-2.46^{+0.70}_{-0.75}$ & 4.4 & 8.8 & $533\pm74$ \\
Draco-388224 & 263.005761 & $+73.230367$ & $10.23^{+0.13}_{-0.37}$ & $-20.05$ & $27.43\pm0.05$ & $-3.13^{+0.82}_{-0.88}$ & 4.3 & 10.0 & $<365$ \\
Draco-486569 & 263.481145 & $+73.280889$ & $10.22^{+0.16}_{-0.39}$ & $-20.98$ & $26.82\pm0.05$ & $-2.02^{+0.56}_{-0.58}$ & 5.1 & 11.3 & $566\pm62$ \\
Draco-228519 & 264.255332 & $+73.061684$ & $10.22^{+0.17}_{-0.43}$ & $-21.13$ & $26.69\pm0.04$ & $-1.46^{+0.45}_{-0.46}$ & 10.9 & 21.0 & $<365$ \\
Draco-305115 & 263.462862 & $+73.191270$ & $10.09^{+0.11}_{-0.24}$ & $-21.53$ & $26.14\pm0.02$ & $-2.36^{+0.30}_{-0.31}$ & 4.7 & 18.5 & $258\pm24$ \\
Draco-234498 & 264.320837 & $+73.099270$ & $9.96^{+0.09}_{-0.93}$ & $-20.30$ & $27.20\pm0.06$ & $-1.21^{+0.67}_{-0.70}$ & 8.2 & 11.0 & $<372$ \\
Draco-408779 & 263.438511 & $+73.264921$ & $9.73^{+0.23}_{-0.59}$ & $-20.80$ & $26.86\pm0.06$ & $-2.25^{+0.76}_{-0.81}$ & 6.1 & 9.1 & $812\pm102$ \\
Draco-522090 & 264.579824 & $+73.272776$ & $9.50^{+0.20}_{-1.18}$ & $-20.02$ & $27.31\pm0.06$ & $-1.77^{+0.78}_{-0.83}$ & 5.4 & 5.6 & $<384$ \\
Draco-91823 & 263.380345 & $+73.037361$ & $9.50^{+0.13}_{-0.63}$ & $-20.78$ & $26.54\pm0.05$ & $-2.56^{+0.65}_{-0.69}$ & 9.1 & 12.1 & $<384$ \\
Draco-83495 & 262.934458 & $+73.038712$ & $9.50^{+0.14}_{-0.89}$ & $-20.97$ & $26.38\pm0.04$ & $-1.74^{+0.50}_{-0.52}$ & 5.5 & 6.6 & $628\pm69$ \\
Draco-286975 & 263.133449 & $+73.172214$ & $9.49^{+0.20}_{-0.52}$ & $-19.86$ & $27.52\pm0.06$ & $-3.53^{+0.92}_{-1.02}$ & 8.1 & 7.8 & $<384$ \\
Draco-471440 & 263.074862 & $+73.280200$ & $9.42^{+0.14}_{-0.76}$ & $-21.46$ & $26.18\pm0.02$ & $-1.97^{+0.35}_{-0.36}$ & 8.8 & 8.4 & $303\pm28$ \\
Draco-92133 & 263.285107 & $+73.041607$ & $9.37^{+0.14}_{-0.54}$ & $-20.70$ & $26.80\pm0.04$ & $-2.67^{+0.57}_{-0.59}$ & 13.6 & 16.6 & $239\pm42$ \\
Draco-206907 & 263.686239 & $+73.072951$ & $9.32^{+0.11}_{-0.62}$ & $-20.40$ & $26.89\pm0.04$ & $-2.05^{+0.50}_{-0.53}$ & 15.5 & 17.5 & $168\pm39$ \\
Draco-364995 & 265.046842 & $+73.144125$ & $9.20^{+0.20}_{-0.99}$ & $-20.26$ & $27.01\pm0.06$ & $-2.03^{+0.76}_{-0.80}$ & 4.1 & 7.1 & $521\pm84$ \\
Draco-102160 & 263.566867 & $+73.047387$ & $9.15^{+0.16}_{-0.55}$ & $-20.04$ & $27.24\pm0.05$ & $-2.61^{+0.72}_{-0.77}$ & 7.3 & 13.8 & $390\pm68$ \\
Draco-324505 & 264.120855 & $+73.181200$ & $9.13^{+0.21}_{-0.97}$ & $-20.12$ & $27.24\pm0.09$ & $-2.35^{+0.93}_{-0.98}$ & 5.1 & 7.3 & $<394$ \\
Draco-71757 & 265.297400 & $+72.942828$ & $9.12^{+0.42}_{-0.50}$ & $-19.67$ & $27.67\pm0.10$ & $-4.37^{+1.50}_{-1.63}$ & 4.9 & 5.0 & $<395$ \\
Draco-18952 & 263.457706 & $+72.907459$ & $9.08^{+0.54}_{-0.61}$ & $-21.29$ & $26.02\pm0.05$ & $-2.14^{+0.61}_{-0.65}$ & 4.5 & 8.1 & $1174\pm96$ \\
Draco-244996 & 264.476982 & $+73.091316$ & $9.06^{+0.18}_{-0.42}$ & $-20.20$ & $27.07\pm0.04$ & $-2.36^{+0.57}_{-0.59}$ & 11.4 & 20.7 & $<396$ \\
Draco-247378 & 264.617429 & $+73.100965$ & $9.04^{+0.22}_{-0.56}$ & $-19.43$ & $27.92\pm0.08$ & $-3.65^{+1.22}_{-1.40}$ & 4.7 & 7.0 & $<397$ \\
Draco-429477 & 264.266490 & $+73.201863$ & $9.01^{+0.12}_{-0.54}$ & $-21.26$ & $26.09\pm0.05$ & $-3.33^{+0.65}_{-0.70}$ & 4.7 & 10.3 & $904\pm118$ \\
Draco-318345 & 264.153720 & $+73.135632$ & $9.01^{+0.16}_{-0.90}$ & $-20.11$ & $27.07\pm0.05$ & $-0.40^{+0.48}_{-0.49}$ & 8.0 & 10.5 & $<398$ \\
Draco-430089 & 264.363116 & $+73.206318$ & $8.95^{+0.17}_{-0.67}$ & $-19.75$ & $27.49\pm0.05$ & $-1.88^{+0.64}_{-0.67}$ & 7.4 & 13.0 & $<400$ \\
Draco-225597 & 264.194095 & $+73.044530$ & $8.93^{+0.27}_{-0.81}$ & $-19.33$ & $28.02\pm0.10$ & $-2.64^{+1.29}_{-1.46}$ & 4.3 & 7.2 & $349\pm192$ \\
Draco-590696 & 264.546740 & $+73.361451$ & $8.92^{+0.19}_{-0.45}$ & $-20.76$ & $26.58\pm0.05$ & $-3.50^{+0.79}_{-0.86}$ & 4.1 & 8.4 & $616\pm99$ \\
Draco-271453 & 265.556580 & $+73.020148$ & $8.92^{+0.25}_{-0.21}$ & $-20.36$ & $27.04\pm0.06$ & $-3.11^{+0.81}_{-0.87}$ & 15.9 & 25.1 & $234\pm56$ \\
Draco-363624 & 264.992025 & $+73.133315$ & $8.85^{+0.32}_{-0.13}$ & $-19.86$ & $27.52\pm0.09$ & $-3.80^{+1.41}_{-1.68}$ & 14.1 & 16.8 & $1256\pm195$ \\
Draco-197949 & 263.641194 & $+73.074500$ & $8.83^{+0.19}_{-0.15}$ & $-20.43$ & $26.89\pm0.04$ & $-1.64^{+0.44}_{-0.46}$ & 25.5 & 44.2 & $<403$ \\
Draco-599415 & 264.757592 & $+73.360057$ & $8.81^{+0.28}_{-1.05}$ & $-20.31$ & $26.92\pm0.05$ & $-0.62^{+0.66}_{-0.69}$ & 5.9 & 7.1 & $371\pm91$ \\
Draco-590545 & 264.507453 & $+73.360562$ & $8.80^{+0.20}_{-0.88}$ & $-20.17$ & $27.02\pm0.05$ & $-1.55^{+0.61}_{-0.64}$ & 4.4 & 8.7 & $<404$ \\
Draco-501243 & 263.821797 & $+73.323645$ & $8.75^{+0.21}_{-0.96}$ & $-19.43$ & $27.87\pm0.08$ & $-1.61^{+0.97}_{-1.04}$ & 4.0 & 7.0 & $<406$ \\
Draco-273061 & 265.577218 & $+73.046368$ & $8.58^{+0.42}_{-0.10}$ & $-21.40$ & $25.82\pm0.03$ & $-2.57^{+0.47}_{-0.50}$ & 11.8 & 32.0 & $862\pm64$ \\
Draco-276156 & 262.861843 & $+73.136545$ & $8.57^{+0.38}_{-0.44}$ & $-21.74$ & $25.62\pm0.02$ & $-1.51^{+0.32}_{-0.32}$ & 14.0 & 21.3 & $683\pm46$ \\
Draco-580190 & 264.407849 & $+73.346308$ & $8.54^{+0.29}_{-0.71}$ & $-20.82$ & $26.59\pm0.04$ & $-1.21^{+0.43}_{-0.45}$ & 7.6 & 11.8 & $438\pm58$ \\
Draco-570652 & 264.067611 & $+73.340047$ & $8.53^{+0.17}_{-0.12}$ & $-21.93$ & $25.23\pm0.01$ & $-1.92^{+0.15}_{-0.14}$ & 38.8 & 84.8 & $277\pm16$ \\
Draco-411773 & 263.844940 & $+73.210435$ & $8.49^{+0.21}_{-0.20}$ & $-21.98$ & $25.51\pm0.03$ & $-1.96^{+0.35}_{-0.36}$ & 10.3 & 34.6 & $1597\pm209$ \\
Draco-79368 & 263.041619 & $+72.995709$ & $8.46^{+0.28}_{-0.43}$ & $-19.92$ & $27.37\pm0.07$ & $-2.75^{+1.01}_{-1.12}$ & 4.9 & 8.1 & $460\pm104$ \\
Draco-273407 & 265.572583 & $+73.052939$ & $8.45^{+0.80}_{-0.07}$ & $-20.96$ & $26.08\pm0.03$ & $-2.57^{+0.42}_{-0.43}$ & 10.7 & 20.4 & $363\pm38$ \\
Draco-90974 & 263.264941 & $+73.030243$ & $8.42^{+0.15}_{-0.25}$ & $-20.61$ & $26.68\pm0.05$ & $-1.90^{+0.57}_{-0.61}$ & 4.0 & 15.4 & $342\pm70$ \\
Draco-491967 & 263.645274 & $+73.323208$ & $8.28^{+0.17}_{-0.19}$ & $-20.93$ & $26.46\pm0.03$ & $-2.14^{+0.37}_{-0.38}$ & 4.8 & 17.4 & $295\pm34$ \\
Draco-301952 & 263.642144 & $+73.162502$ & $8.24^{+0.28}_{-0.28}$ & $-20.81$ & $26.24\pm0.04$ & $-2.47^{+0.44}_{-0.45}$ & 7.0 & 16.7 & $599\pm58$ \\
Draco-499353 & 263.888839 & $+73.307425$ & $8.17^{+0.24}_{-0.57}$ & $-20.05$ & $27.20\pm0.09$ & $-2.29^{+1.02}_{-1.11}$ & 4.5 & 4.5 & $<424$ \\
Draco-278258 & 262.804044 & $+73.158071$ & $8.14^{+0.18}_{-0.46}$ & $-20.32$ & $27.00\pm0.06$ & $-3.56^{+0.95}_{-1.08}$ & 8.9 & 1.5 & $425\pm190$ \\
Draco-89148 & 263.141818 & $+73.014196$ & $8.11^{+0.13}_{-0.34}$ & $-20.39$ & $26.83\pm0.05$ & $-1.71^{+0.65}_{-0.69}$ & 5.7 & 6.1 & $<426$ \\
Draco-261861 & 264.913548 & $+73.071995$ & $8.10^{+0.16}_{-0.33}$ & $-20.02$ & $27.35\pm0.08$ & $-1.25^{+0.93}_{-0.99}$ & 4.1 & 3.1 & $748\pm140$ \\
Draco-528437 & 264.934976 & $+73.253514$ & $8.03^{+0.21}_{-0.44}$ & $-19.67$ & $27.60\pm0.08$ & $-2.40^{+0.90}_{-0.96}$ & 5.4 & 3.4 & $458\pm250$ \\
Draco-65450 & 265.073791 & $+72.952933$ & $8.03^{+0.18}_{-0.34}$ & $-20.51$ & $26.58\pm0.04$ & $-2.09^{+0.52}_{-0.53}$ & 7.3 & 9.2 & $<428$ \\
Draco-694143 & 265.233218 & $+73.185843$ & $10.88^{+0.21}_{-1.27}$ & $-19.77$ & $27.96\pm0.09$ & $-2.74^{+1.24}_{-1.34}$ & 4.2 & 7.7 & $<350$ \\
Draco-249181 & 265.294310 & $+73.011468$ & $10.50^{+0.20}_{-0.51}$ & $-20.35$ & $27.25\pm0.07$ & $-3.18^{+0.99}_{-1.09}$ & 4.1 & 8.7 & $221\pm61$ \\
Draco-314558 & 263.722207 & $+73.073082$ & $9.19^{+0.21}_{-1.04}$ & $-19.49$ & $27.79\pm0.09$ & $-2.46^{+1.10}_{-1.21}$ & 4.1 & 6.5 & $<393$ \\
Draco-239212 & 265.058748 & $+73.023209$ & $8.87^{+0.34}_{-0.46}$ & $-19.59$ & $27.74\pm0.12$ & $-4.41^{+1.85}_{-1.59}$ & 4.2 & 6.2 & $<402$ \\
Draco-286379 & 263.185992 & $+73.067129$ & $8.36^{+0.47}_{-0.66}$ & $-20.86$ & $26.34\pm0.04$ & $-0.87^{+0.44}_{-0.44}$ & 4.2 & 9.3 & $545\pm74$ \\
A3128-142998 & 52.385562 & $-52.475831$ & $10.28^{+0.85}_{-1.11}$ & $-21.32$ & $26.27\pm0.09$ & $-1.73^{+0.77}_{-0.93}$ & 4.3 & 12.1 & $590\pm134$ \\
A3128-216690 & 52.588468 & $-52.316040$ & $8.83^{+1.57}_{-0.59}$ & $-21.25$ & $26.21\pm0.09$ & $-1.41^{+0.73}_{-0.89}$ & 4.8 & 9.7 & $965\pm201$ \\
A3128-100298 & 52.460258 & $-52.621220$ & $8.45^{+0.11}_{-0.28}$ & $-21.16$ & $26.15\pm0.06$ & $-3.57^{+0.88}_{-1.18}$ & 4.3 & 7.5 & $297\pm70$ \\
A3128-134308 & 53.004751 & $-52.595325$ & $8.14^{+0.04}_{-0.29}$ & $-22.69$ & $24.63\pm0.05$ & $-3.39^{+0.63}_{-0.76}$ & 4.0 & 0.0 & $834\pm99$ \\
A3128-454805 & 53.041073 & $-52.383289$ & $9.02^{+1.37}_{-0.25}$ & $-20.94$ & $26.39\pm0.14$ & $-6.00^{+2.83}_{-0.00}$ & 5.6 & 5.6 & $1163\pm370$ \\
A3128-396909 & 52.932013 & $-52.439940$ & $8.88^{+1.63}_{-0.32}$ & $-20.98$ & $26.61\pm0.12$ & $-2.71^{+1.39}_{-2.23}$ & 5.2 & 11.2 & $<386$ \\
\enddata
\end{deluxetable}

\par\onecolumngrid

\subsection{Candidate Vetting and SEDs}
\label{app:hotpix}

\begin{figure*}
\includegraphics[width=\linewidth]{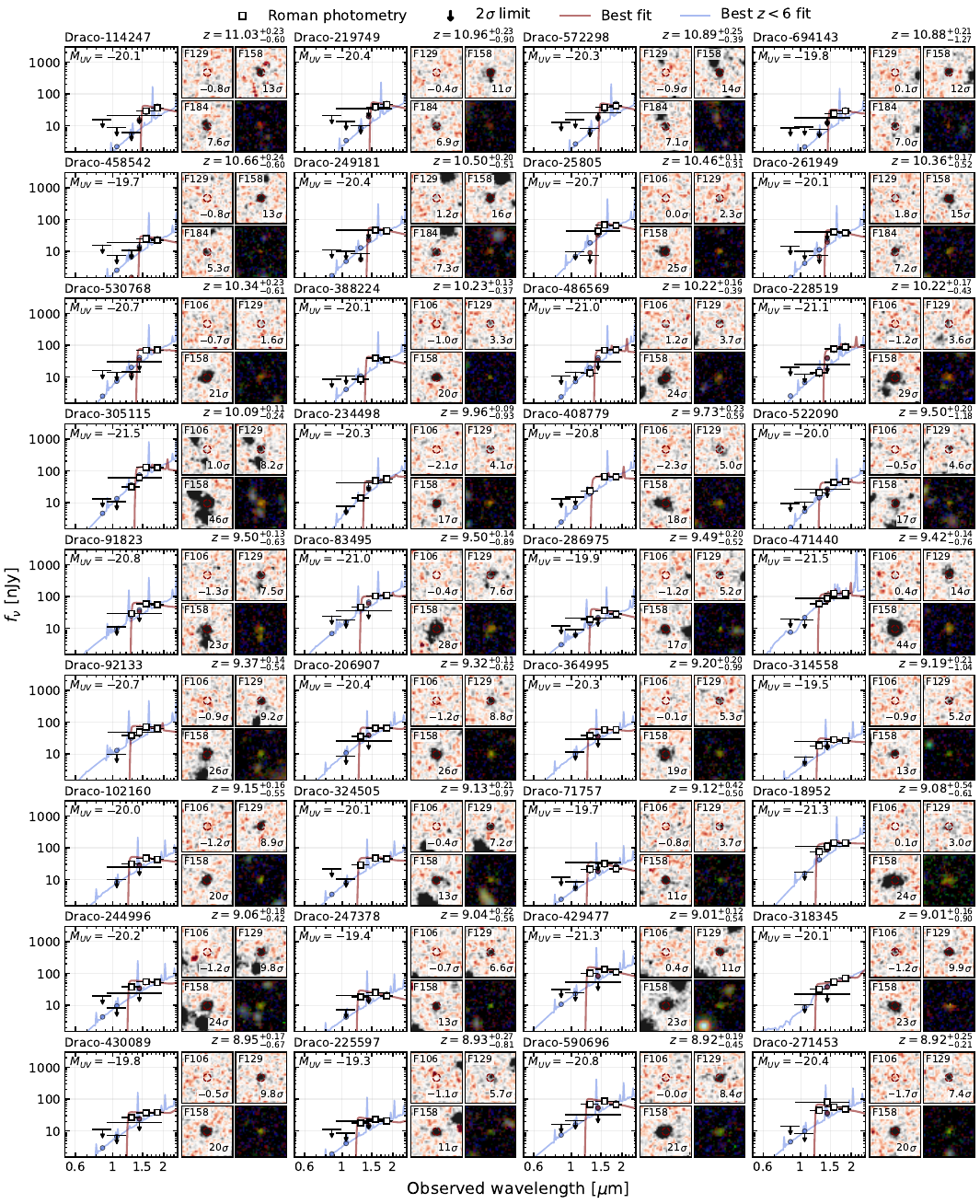}
\caption{\textbf{SEDs and imaging cutouts of our high-$z$
galaxy candidates.} Best-fit high- and low-redshift SEDs
are shown in red and blue, respectively. The observed
photometry and $2\sigma$ upper limits are shown in black.}
\label{fig:candidates_p1}
\end{figure*}

\begin{figure*}
\includegraphics[width=\linewidth]{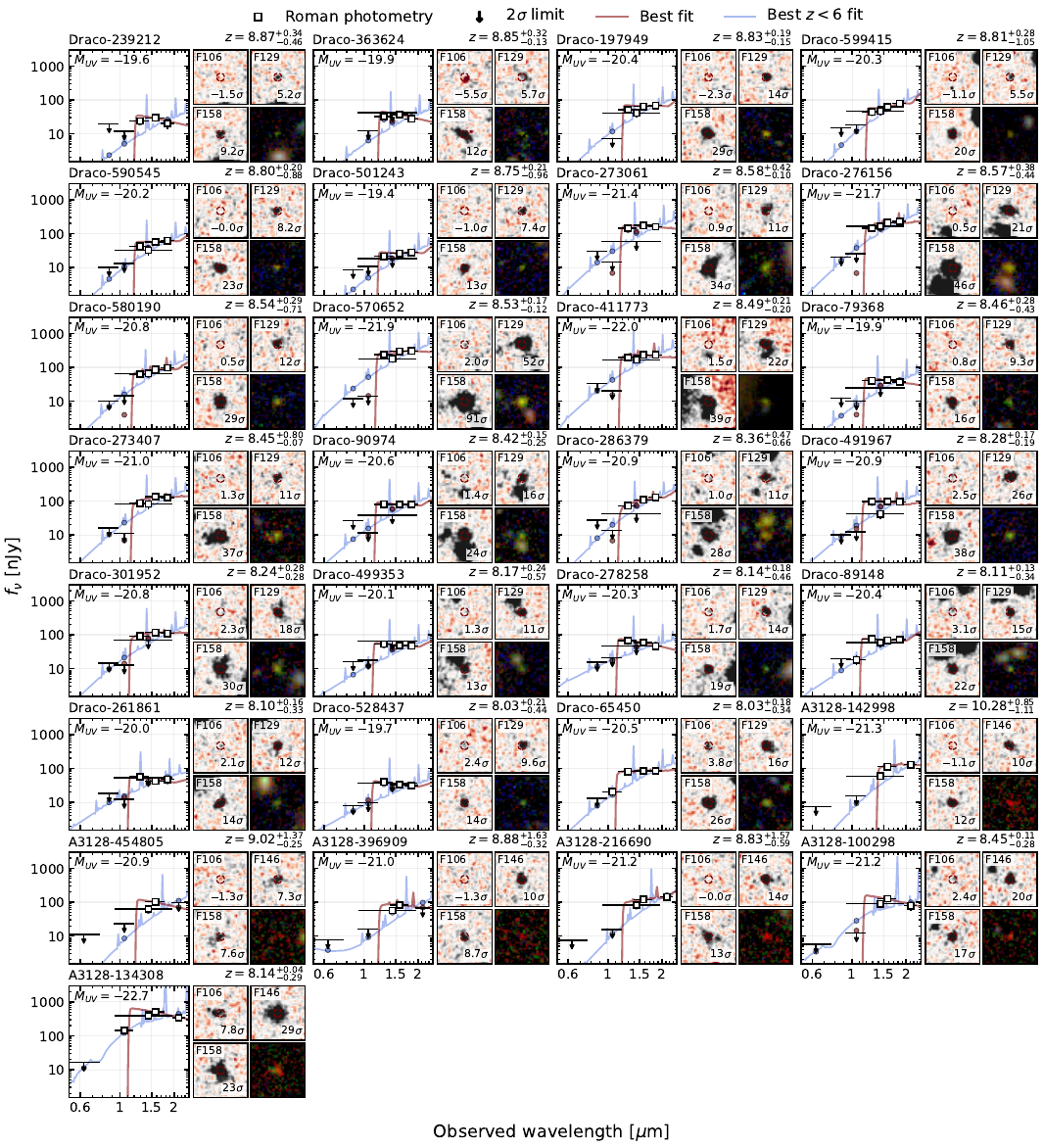}
\caption{Same as \autoref{fig:candidates_p1},
for the remaining candidates.}
\label{fig:candidates_p2}
\end{figure*}

As discussed in \autoref{sec:sample}, persistent hot pixels can mimic high-$z$ dropouts when observations in multiple filters share the same pointing. In \autoref{fig:hotpix}, we illustrate this effect
for a spurious source in A3128, which reaches S/N$=28$ in the unmasked F158 stack but disappears when unstable pixels are masked prior to resampling. In contrast, the galaxy candidate A3128-100298 is
consistently recovered across individual exposures and in the final mosaic.
The SEDs and imaging cutouts of the full sample are presented in
Figures~\ref{fig:candidates_p1} and \ref{fig:candidates_p2}.

\begin{appendixfigure}
\includegraphics[width=\linewidth]{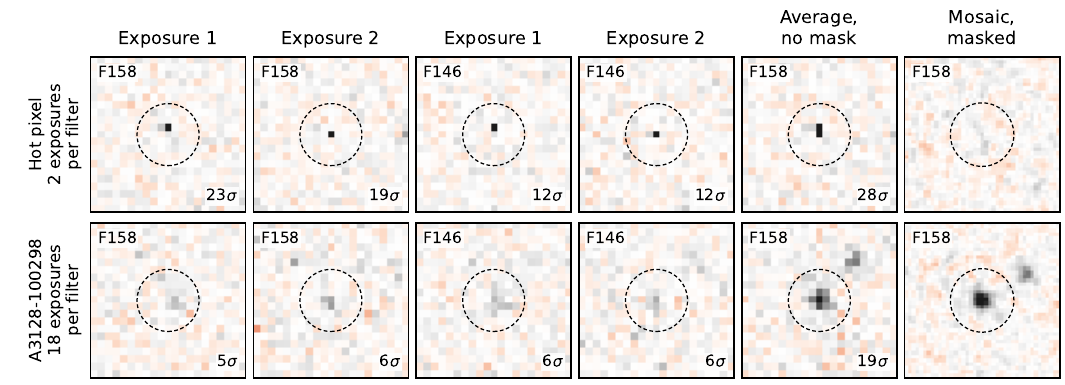}
\caption{\textbf{Hot detector pixels can mimic highly
significant two-band dropouts in \rst\ imaging.}
We compare a hot pixel (top) with the galaxy candidate
A3128-100298 (bottom). From left to right, we show two
individual exposures in each of F158 and F146, the
unmasked average of all F158 exposures, and our final
F158 mosaic with unstable pixels masked before resampling.
The hot pixel produces a spurious $28\sigma$ detection
in the unmasked stack but is absent from the final mosaic,
while the galaxy candidate is recovered consistently.
The cutouts are $3\farcs4$ across and scaled to
$\pm4\sigma$, with aperture S/N indicated.}
\label{fig:hotpix}
\end{appendixfigure}

\clearpage

\bibliographystyle{aasjournal}
\bibliography{refs}

\end{document}